# Strain susceptibility of vanadium in silicon carbide

Christina Wicker,[1, 2] Nolan Bitner,[1, 2] Benedikt Tissot,[3] Guodong Bian,[4, 5] Jonghoon Ahn,[2, 6, b)] Benjamin Pingault,[1, 2, 7] Ádám Gali,[4, 8, 9] Guido Burkard,[10] F. Joseph Heremans,[1, 2, 7, a)] and David D. Awschalom[1, 2, 7, 11, a)]

1) *Pritzker School of Molecular Engineering, University of Chicago, Chicago, IL 60637, USA*
2) *Material Science Division, Argonne National Laboratory, Lemont, IL 60439, USA*
3) *Center for Hybrid Quantum Networks, Neils Bohr Institute, University of Copenhagen, Blegdamsvej 17, 2100 Copenhagen, Denmark*
4) *HUN-REN Wigner Research Centre for Physics, Institute for Solid State Physics and Optics, P.O. Box 49, H-1525 Budapest, Hungary*
5) *School of Chemistry, University of Birmingham, Edgbaston, Birmingham, B15 2TT, UK*
6) *Center for Molecular Engineering, Argonne National Laboratory, Lemont, IL 60439, USA*
7) *Q-NEXT, Argonne National Laboratory, Lemont, IL 606439, USA*
8) *Department of Atomic Physics, Institute of Physics, Budapest University of Technology and Economics, Műegyetem rakpart 3., 1111 Budapest, Hungary*
9) *MTA-WFK Lendület “Momentum” Semiconductor Nanostructures Research Group, P.O. Box 49, H-1525 Budapest, Hungary*
10) *Department of Physics, University of Konstanz, D-78457 Konstanz, Germany*
11) *Department of Physics, University of Chicago, Chicago, IL 60637, USA*

The substitutional vanadium ($V^{4+}$) defect in silicon carbide has recently attracted significant attention as a promising spin-photon interface for quantum networking due to its bright telecom wavelength emission and long-lived spin states. Understanding this defect’s response to strain is crucial to enable effective use in quantum technologies, both to compensate for the effects of residual strain and as a mechanism to modify spin and optical properties. Here, we apply controlled, variable strain to $V^{4+}$ defects in 4H and 6H silicon carbide and observe orbital energy shifts and modified selection rules in agreement with recent theoretical predictions. We quantify these effects and find that multiple inequivalent lattice sites of $V^{4+}$:SiC possess large strain-orbit couplings in the range of 1-3 PHz/strain. Furthermore, analysis of the ground state Hamiltonian indicates these large strain-orbit couplings will likely produce spin-strain couplings on the order of 100 THz/strain, comparable with the highest previously known strain susceptibilities for any optically active spin defect, and 3-4 orders of magnitude stronger than previously studied defects in silicon carbide. Spin-strain couplings of this magnitude indicate that $V^{4+}$:SiC is a strong candidate for implementing efficient, coherent coupling between optically active spin defects and microwave frequency phonons.

Implementation of quantum technologies requires effective control and coupling between quantum systems. While this control is typically realized using electromagnetic fields, strain fields provide an interesting alternative coupling for solid-state quantum systems. In semiconductor color centers, the surrounding lattice strain can modify the electric potential that shapes the defect’s orbital wavefunctions, resulting in modified transition energies and selection rules, as well as coupling to acoustic phonons. These interactions can be used to tune the optical transitions of different defects into indistinguishability[1,2] thereby enabling quantum interference of the emitted photons[3,4], suppress phonon mediated decoherence[1,5,6], drive otherwise forbidden transitions[5], and coherently control the defect[7–9].

Here we focus on understanding the strain-coupling of the substitutional vanadium defect in silicon carbide ($V^{4+}$:SiC). This defect has recently attracted interest for its bright emission in the telecom O-band[10], compatible with telecommunication technologies, and the favorable host properties of silicon carbide, including its large electronic-band gap, low nuclear spin concentration, and mature fabrication techniques. Recent theoretical work has predicted large strain-orbit coupling[11], but until now experimental studies of the strain susceptibility have been limited. Notably, Koller et al. recently demonstrated how strain could modify hyperfine selection rules of the vanadium $\alpha$-site in 4H-SiC[12], suggesting a path towards using strain to engineer improved $V^{4+}$:SiC spin qudits. Here we perform a systematic experimental study of the orbital strain susceptibility of $V^{4+}$:SiC in 4H and 6H polytypes, demonstrating strong tunability of the optical transition frequencies and modification of the optical selection rules. The measured orbital susceptibilities are subsequently used to estimate spin-strain susceptibilities and propose ways to use strain control of the defect for enhanced performance and development of quantum technologies.

The $V^{4+}$:SiC defect is formed by a vanadium atom substituting for a silicon atom in the SiC lattice. The singly occupied $3d$ orbitals of the vanadium are mixed by the $C_{3v}$ crystal field to form a low-lying ground state doublet and a higher energy doublet and singlet (See Figure 1(a) and SI section 2 for more details). These defects can occur on multiple inequivalent substitutional sites. In 4H-SiC there is a quasi-cubic ($k$) and a quasi-hexagonal ($h$) site and in 6H-SiC there are two quasi-cubic ($k_1$, $k_2$) and one quasi-hexagonal site ($h$). The immediate neighborhood of $k$ and $h$ sites are shown in Figure 1(b). The sites also have separate labels for their photoluminescence lines ($\alpha$ and $\beta$ for 4H and $\alpha$, $\beta$, and $\gamma$ for 6H[10]). Previous work established that the $\alpha$ optical line corresponds to the $k$ site and the $\beta$ line to the $h$ site in 4H-SiC, and in 6H-SiC $\alpha$, $\beta$ and $\gamma$ correspond to the $k_2$, $k_1$, and $h$ sites respectively[13].

Tissot et. al. recently predicted the effect of strain on the orbital states of this defect[11]. Elements of the strain

a) Corresponding authors: F. J. Heremans, heremans@anl.gov; D. D. Awschalom, awsch@uchicago.edu
b) Present Affiliation: Toyota Research Institute of North America, Toyota Motor North America, Ann Arbor, Michigan 48105, USA

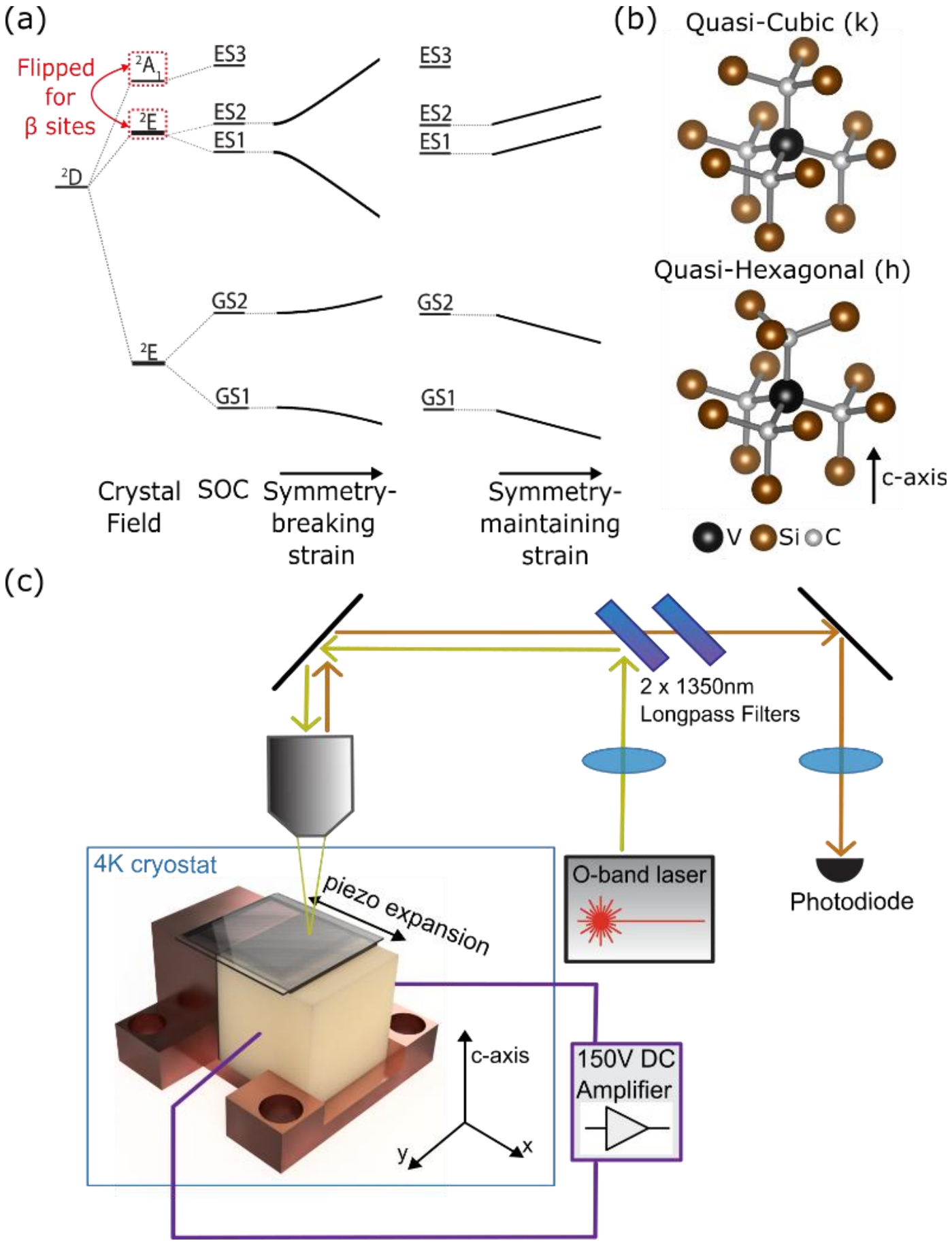

FIG. 1. (a) Level structure of $V^{4+}$ defects in silicon carbide and the effect of strain. Uniaxial strain perpendicular to the crystal c-axis and shear strain result in increasing splittings of the ground and excited state orbital doublets. Strain applied along the c-axis results in changes in the overall energies of each orbital grouping (b) Local neighborhoods of vanadium on the different types of inequivalent site within the SiC lattice. (c) Schematic of the setup used to measure strain dependent photoluminescence of $V^{4+}$:SiC including the bulk piezoelectric actuator, and custom built confocal microscope.

tensor $\varepsilon_{ij} = \frac{1}{2}\left(\frac{\partial u_i}{\partial j} + \frac{\partial u_j}{\partial i}\right)$ where $i, j = x, y, z$ and $u_i$ is the displacement in direction $i$, can be assigned to the reduced strain tensor elements $\left(\varepsilon_{nm}^x, \varepsilon_{nm}^y, \varepsilon_{nm}^z\right)$ as shown in equations (3-5) where the subscripts $n, m = 0, 1, 2$ denote the singlet, 0, ground state doublet, 1, or excited state doublet, 2. The reduced strain components can be assigned to the irreducible representations of $C_{3v}$ and couple to orbital operators. The eigenvalues of the strain Hamiltonian in an orbital-double subspace ($n = m = 1,2$) are:

$$E_{n,\pm} = \varepsilon_n + \varepsilon_{nn}^z \pm \frac{1}{2}\text{sign}(\lambda_{nn}^z)\Delta_n \tag{1}$$

$$\Delta_n = \sqrt{(\lambda_{nn}^z)^2 + 4(\varepsilon_{nn}^x)^2 + 4\left(\varepsilon_{nn}^y\right)^2} \tag{2}$$

$$\varepsilon_{nm}^x = s_{nm}^x \varepsilon_{yz} + s_{nm}^x{}' \frac{(\varepsilon_{yy} - \varepsilon_{xx})}{2} \tag{3}$$

$$\varepsilon_{nm}^y = s_{nm}^x \varepsilon_{yz} + s_{nm}^x{}' \varepsilon_{xy} \tag{4}$$

$$\varepsilon_{nm}^z = s_{nm}^z \varepsilon_{zz} + s_{nm}^z{}' \frac{(\varepsilon_{yy} + \varepsilon_{xx})}{2} \tag{5}$$

Where $\varepsilon_n$ is the crystal field energy of the doublet, $\lambda_{nn}^z$ is the spin-orbit coupling energy, and $s_{nm}^x$, $s_{nm}^x{}'$, $s_{nm}^z$, and $s_{nm}^z{}'$ are the strain-susceptibility parameters. The reduced strain components $\varepsilon_{nm}^x$ and $\varepsilon_{nm}^y$ describe strain that distorts the $C_{3v}$ symmetry of the defect and have the effect of increasing the energy splitting of an orbital doublet. In contrast, the $\varepsilon_{nm}^z$ component describes symmetry-maintaining strain which merely shifts the relative energy of the different orbital doublets. These effects are depicted for the 4H-$\alpha$ site in Figure 1(a).

To experimentally characterize the effects of strain on vanadium in silicon carbide, we prepare ~100 $\mu$m thick pieces of vanadium doped silicon carbide and epoxy them to bulk linear piezoelectric actuators. The actuation direction is perpendicular to the sample c-axis and application of a voltage ($V_{\text{piezo}}$) to the actuator predominately applies transverse strain, see Figure 1(c). Electron-irradiation and annealing was also used to create divacancy defects before attaching the sample to the piezo actuator, for use in strain calibration (see SI section 1 for sample preparation details). Finite element modeling of the sample assembly indicates that the dominant transverse strain tensor component affected by varying $V_{\text{piezo}}$ is $(\varepsilon_{yy} - \varepsilon_{xx})/2$, with the effect on other transverse strain components being at least an order of magnitude weaker (See SI section 3). The sample assembly is installed inside a closed-cycle, 4 K helium cryostat equipped with a custom-built confocal microscope in order to perform photoluminescence measurements of the ensemble of defects at cryogenic temperatures.

We perform photoluminescence excitation spectroscopy (PLE) as we sweep $V_{\text{piezo}}$ from 0 to 150 V (Figure 2(a-d)). The optical spectra are measured between 1270 and 1360 nm for the 4H- and 6H- $\alpha$ and $\beta$ sites. We observe significant shifts of the optical lines on the order of 10s of GHz and observe increasing orbital doublet splittings with increased $V_{\text{piezo}}$. We note that, even with $V_{\text{piezo}} = 0$, the PLE spectrum is modified from the unstrained bulk case, displaying increased orbital doublet splittings (see SI section 2.1 for more details). We attribute this initial offset to strain produced by the mismatched thermal contraction coefficients of the membrane, piezoelectric actuator, and epoxy during the process of cooling down from room temperature to 4K.

We calibrate the strain-orbit coupling parameter $s_{nn}^x{}'$ for each of the $V^{4+}$:SiC orbital doublets by comparing the strain response of co-located divacancy defects. The orbital strain susceptibilities of divacancies in 4H-SiC have previously been calibrated by Falk et. al.[14]. We measured the photoluminescence (PL) spectrum of divacancies under off-resonant excitation at the same sample locations and $V_{\text{piezo}}$ used in the vanadium PLE measurements. The strain induced orbital splittings of PL2 (*kk*) divacancies are then calculated from the PL spectra and compared to the splittings observed in each of the vanadium orbital doublets under the same strain conditions. We use this data to fit the ratio between the PL2 strain susceptibility and the strain susceptibility of each of the vanadium orbital doublets in 4H-SiC. The ratios determined by the fitting, as well as further details about the calibration procedure, can be found in SI section 5 and SI Table SV. From these ratios and the PL2 strain susceptibility measured by Falk et. al.[14] we can determine $s_{nn}^x{}'$ for each of the $V^{4+}$:SiC orbital doublets in 4H-SiC. The results of this process are found in Table I.

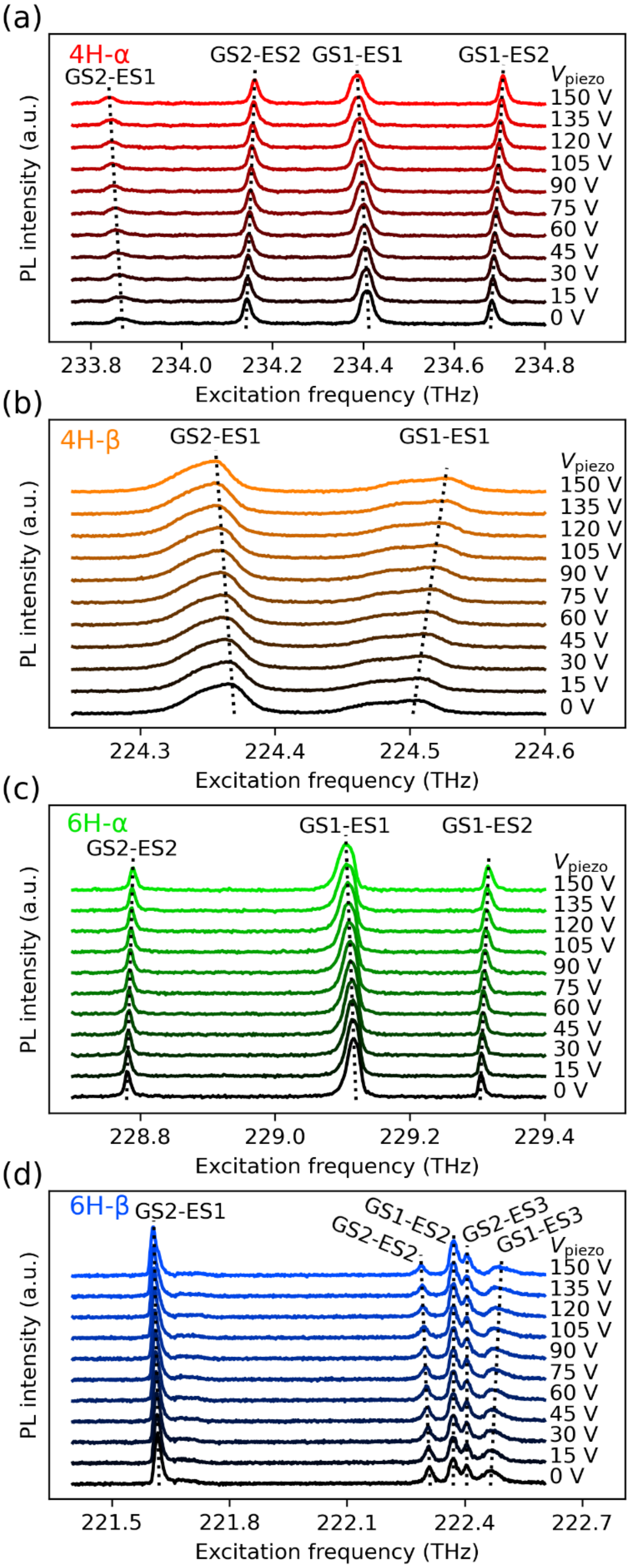

FIG. 2. PLE spectra of the different inequivalent sites of $V^{4+}$:SiC in 4H- and 6H- SiC as a function of the voltage $V_{piezo}$ applied to the bulk piezoelectric actuator. (a) 4H-$\alpha$ (b) 4H-$\beta$ (c) 6H-$\alpha$ (d) 6H-$\beta$ Measurements were conducted at 4K.

Using the strain susceptibilities of PL2 and the vanadium defect sites in 4H-SiC, we estimate, via fitting to equation (2), that the $(\varepsilon_{yy} - \varepsilon_{xx})/2$ strain applied by the piezo actuator follows an approximately linear relationship of $(1.0 \pm 0.5) \times 10^{-7}$ strain/volt with an offset non-axial strain from thermal contraction at this sample location of $(\varepsilon_{yy} - \varepsilon_{xx})/2 \approx (2.2 \pm 1.2) \times 10^{-5}$ and $\varepsilon_{xy} \approx (-3.1 \pm 1.4) \times 10^{-5}$. This initial strain shows good agreement with finite element modelling of the thermal contraction process (see SI sections 3 and 4). Based on this agreement with the finite element model, we expect defects in an identical 6H-SiC sample to experience similar strain at the same sample locations. We determine the ratios between the strain susceptibilities of the different orbital doublets within the 6H sample via a similar fitting procedure as was used to determine the PL2/vanadium susceptibility ratios (see SI section 4). The results of this calibration can be found in Table I, and fits of equation 2 to the calibrated orbital splitting data are shown in Figure 3.

To further develop our theoretical understanding of the strain response and of $V^{4+}$:SiC and further validate our calibration, we perform *ab initio* calculations to numerically model the strain coupling parameters of the different defect sites. The vanadium defect is modeled in a 576-atom 4H-SiC supercell ($6 \times 6 \times 2$) and in a 432-atom 6H-SiC supercell ($6 \times 6 \times 1$), with tensile and compressive strains applied by directly elongating or contracting the lattice vectors (see SI section 6 for additional computational and modeling details). The calculated strain coupling parameter results are shown in Table I. This work expands on and refines the susceptibilities previously calibrated by Tissot et. al.[11] as the larger supercell is expected to produce more accurate values for the excited state susceptibility, and the simulation has been extended to multiple inequivalent sites in 4H- and 6H-silicon carbide.

Our estimates of the strain susceptibilities from the PLE study and density functional theory (DFT) agree up to a factor of three for the 4H-SiC sample and two for the 6H-SiC sample. The difference in the multiplicative factor between the polytypes may be attributed to the different strain calibration approaches for 4H- and 6H-SiC. Due to the offset between theory and experiment, we use the ratios between the susceptibilities of different orbital doublets within each polytype to compare the results. In 4H-SiC we see excellent agreement between the ratio for the ground state susceptibilities of the $\alpha$ and $\beta$ sites (experimental) and the $k$ and $h$ sites (calculation). The ratio between the ground and excited state of the $\alpha$ site also shows decent agreement with the ratio for the $k$ site orbitals, though not as close as the ground state ratio, possibly due to the larger excited state wavefunction relative to the supercell in the DFT calculation. In 6H-SiC we see a similar agreement between the experiment and calculation for the ground state ratio of the $\alpha$ and $\beta$ sites as well as between the ground and excited state orbitals of the $\alpha$ and $k_2$ sites, but the $\beta$ and $k_1$ sites show a significant discrepancy between the excited/ground state susceptibility ratio. Interestingly, the ratio calculated for the 6H-$h$ site shows much better agreement with the experimental results for the 6H-$\beta$ site. Our results indicate the possibility that the site assignment for the 6H -$\beta$ and -$\gamma$ sites should be reversed from the currently accepted assignment[13], a topic that we believe deserves further exploration.

In addition to modifying the wavelength of the PLE peaks, we observe that varying the applied strain also changes the brightness of each optical transition (Figure 4). The relative transition intensities recorded by PLE are significantly modified from the unstrained defects (see SI section 2.1) and when sweeping $V_{\text{piezo}}$ from 0 V to 150 V we observe transition brightness changes of up to 10 percent. Tissot et al. described how symmetry-breaking strain results in orbital mixing that causes symmetry-forbidden transitions to become allowed while reducing the strength of previously allowed transitions[11]. We observe good agreement with this theoretical description, as we are able to use their model for the dipole[11] to predict the transition brightness for each site up to a scaling factor, which accounts for specifics of the optical relaxation (see Figure 4 and SI section 4). This suggests significant potential to engineer the optical selection rules of $V^{4+}$:SiC defects, for example to create optical Λ systems, as the modest strains utilized in our experiments were sufficient to observe substantial section rule relaxation and at larger strains, transition dipole changes exceeding an order of magnitude could be possible.

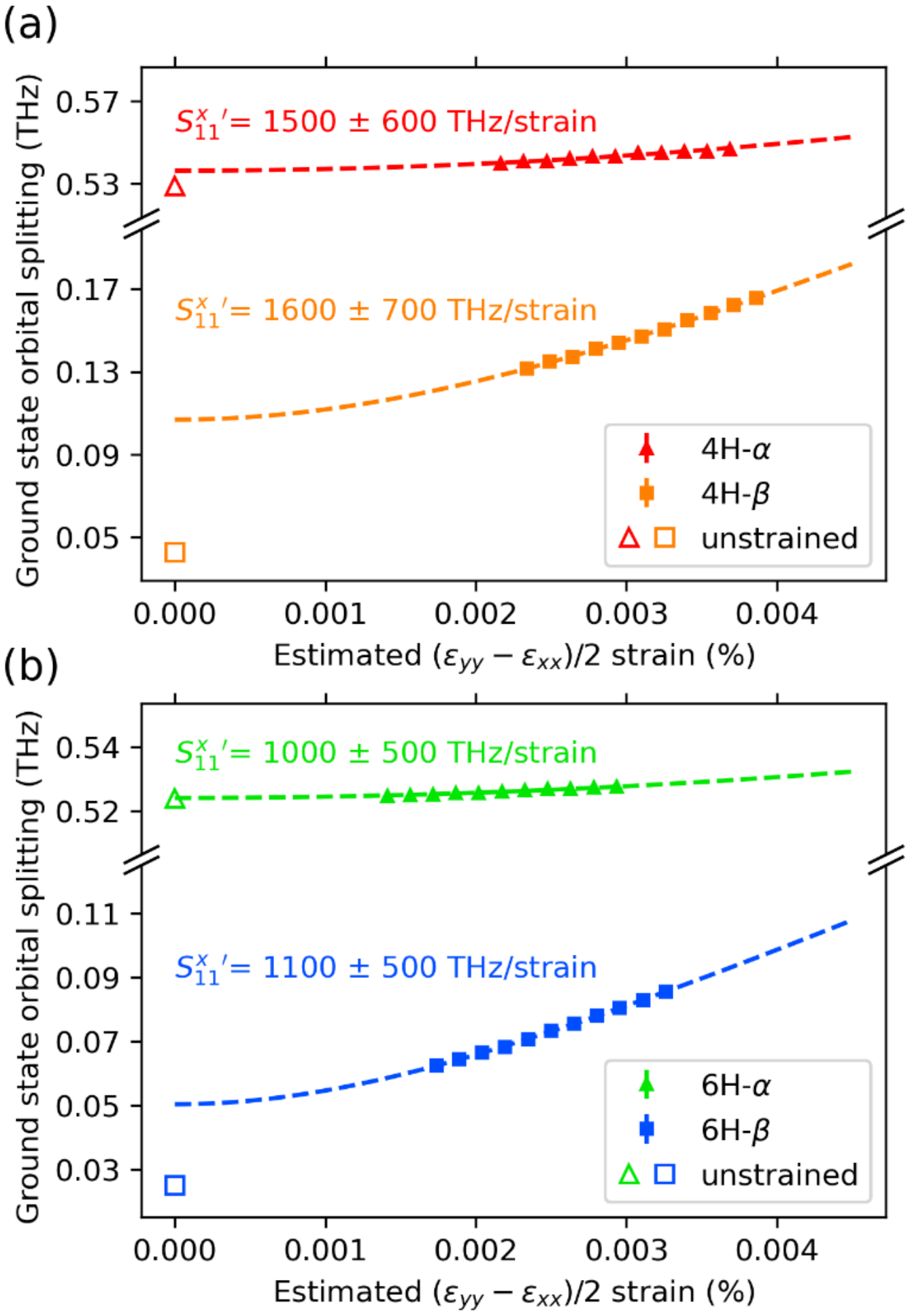

FIG. 3. GS2-GS1 orbital splitting versus estimated $(\varepsilon_{yy} - \varepsilon_{xx})/2$ strain for the different inequivalent sites in (a) 4H- and (b) 6H- silicon carbide. The strain component magnitude in 4H-SiC is estimated by fitting a strain-to-voltage ratio using the strain susceptibilities of PL2 divacancies and the vanadium defect orbitals. The dashed line in (a) is the fit used to estimate the applied strain. The strain to voltage ratio in (b) is assumed to be the same as in (a) and the dashed lines are the fits used to determine the strain susceptibilities of the 6H orbitals (see SI section 5 for more details). The empty marks are the orbital splittings of unstrained defects in separate bulk samples. The fit lines do not always intersect the nominally unstrained defects due to the presence of additional nonzero transverse strain components such as $\varepsilon_{xy}$ in the piezo mounted samples. Error bars represent one standard deviation from the mean but are smaller than the data markers.

The interplay of orbital mixing and spin-orbit coupling can also enable spin-strain coupling. We estimate the spin-strain susceptibilities of $V^{4+}$:SiC for an electron spin (S=1/2) within an orbital sub-level with spin degeneracy split by a magnetic field according to the Zeeman effect. According to perturbation theory (See SI section 8), we expect the spin-strain coupling to be approximately:

$$\chi_{nn}^{x}{}' \approx \frac{g\mu_B B_x}{\lambda_{nn}^{z}} \times s_{nn}^{x}{}' \tag{6}$$

Where $\mu_B$ is the Bohr magneton, $B_x$ is the magnetic field amplitude in the $x$ direction, $\lambda_{nn}^{z}$ is the spin-orbit coupling, and $s_{nn}^{x}{}'$ is the orbital strain susceptibility. The spin-strain susceptibility depends on the magnetic field as shown in equation (6) provided $g\mu_B B \ll \lambda_{nn}^{z}$. Here $g$ is the free electron spin g-factor ~2. Estimated spin-strain susceptibilities at $B_x = 150$ mT are shown in Table I. We note that the $\beta$ sites show very large estimated spin-strain susceptibilities exceeding 150 THz/strain. Large spin-strain coupling suggests $V^{4+}$:SiC may enable coherent coupling to acoustic resonators, and sufficiently strong spin-resonator coupling could be used to mediate spin-spin interactions, or to develop hybrid quantum systems[15][16].

The spin-resonator coupling rate is $g_c/2\pi = \chi_{nn}^{x}{}' \times \varepsilon_{ZPF}$ where $\varepsilon_{ZPF}$ is the zero-point strain induced by a single phonon. $\varepsilon_{ZPF}$ as large as $10^{-8}$ can be achieved with resonator designs such as phononic crystal cavities[17]. If combined with the large predicted spin-strain susceptibilities for the $\beta$ sites of $V^{4+}$:SiC (Table I) this could enable spin-resonator coupling rates on the order of a few MHz, comparable to the state-of-the-art for other defect systems[18]. This might also exceed the decay rates of the system, as initial measurements have shown sub-megahertz spin dephasing rates for the 4H-$\alpha$ site[19] and at the frequency of the $V^{4+}$:SiC spin transitions (~500 MHz[10]) a Q-factor of $10^4$ would be sufficient to give sub-megahertz cavity decay rates. While such a resonator has not yet been shown in silicon carbide, Q-factors in the range of $10^5$-$10^7$ have been demonstrated for several other silicon carbide resonator designs[9,20–23]. These properties position $V^{4+}$:SiC as an important system for probing new regimes of spin-phonon interaction.

In summary, we present the first experimental characterization of the strain-orbital susceptibility of the vanadium in silicon carbide. Our measurements revealed large orbital-strain couplings exceeding 1 PHz/Strain for multiple sites in 4H- and 6H-SiC. We have also extended upon work by Tissot et al. and introduced improved first principles calculations of the strain-orbit couplings for $\alpha$ and $\beta$ sites in both 4H- and 6H-SiC, validating our experimentally measured susceptibilities. Furthermore, we predict that these defects will allow for exceptionally large spin-strain couplings approaching 200 THz/Strain for the $\beta$ sites in both 4H- and 6H-SiC. These spin-strain couplings are on par with state-of-the-art susceptibilities measured for the silicon vacancy center in diamond at similar fields[1], and would be four orders of magnitude larger than other defects in silicon carbide[9,14,24].

TABLE I. Strain susceptibilities for the 4H and 6H silicon carbide $\alpha$ and $\beta$ sites. Here the subscripts "11" and "22," label ground and excited state orbital doublets, respectively, such that for the 6H-$\beta$ site the $\lambda_{22}^{z}$ refers to the orbital splitting of the ES2 and ES3 states, and for the $\alpha$ sites $\lambda_{22}^{z}$ refers to the splitting between ES1 and ES2. There is no $s_{22}^{x}{}'$ for the 4H-$\beta$ site since the excited state orbital doublet lies above the conduction band. Spin-strain susceptibilities are calculated for a magnetic field of 150 mT. Values for $\lambda_{nn}^{z}$ used to calculate $\chi_{nn}^{x}{}'$ are from Wolfowicz et. al.[10] and are consistent with the orbital splittings measured in this experiment. (theor.) values are determined from DFT calculations. The error bars on the DFT values are the error of the fit to the splittings vs lattice distortion and do not include any systematic sources of error from the calculation.

| | **4H-$\alpha$** | **4H-$\beta$** | **6H-$\alpha$** | **6H-$\beta$** | |
|---|---|---|---|---|---|
| $s_{11}^{x}{}'$(THz/strain) | $1500 \pm 600$ | $1600 \pm 700$ | $1000 \pm 500$ | $1100 \pm 500$ | |
| $s_{22}^{x}{}'$(THz/strain) | $-2800 \pm 1100$ | - | $1700 \pm 800$ | $1300 \pm 600$ | |
| $s_{22}^{x}{}'/s_{11}^{x}{}'$ | $-1.87 \pm 0.02$ | - | $1.65 \pm 0.03$ | $1.209 \pm 0.004$ | |
| $s_{11}^{x}{}'(\beta)/s_{11}^{x}{}'(\alpha)$ | $1.106 \pm 0.013$ | | $1.02 \pm 0.02$ | | |
| $\chi_{11}^{x}{}'$(GS1) (THz/strain) | $12 \pm 5$ | $160 \pm 60$ | $8 \pm 4$ | $180 \pm 80$ | |
| | **4H-$k$** | **4H-$h$** | **6H-$k_2$** | **6H-$k_1$** | **6H-$h$** |
| $s_{11}^{x}{}'$(theor.) (THz/strain) | $510 \pm 4$ | $534 \pm 3$ | $600 \pm 30$ | $540 \pm 30$ | $570 \pm 40$ |
| $s_{22}^{x}{}'$(theor.) (THz/strain) | $-1088 \pm 7$ | - | $756 \pm 13$ | $1440 \pm 30$ | $790 \pm 80$ |
| $s_{22}^{x}{}'/s_{11}^{x}{}'$ (theor.) | $-2.13 \pm 0.02$ | - | $1.26 \pm 0.06$ | $2.65 \pm 0.17$ | $1.39 \pm 0.18$ |
| $s_{11}^{x}{}'(\beta)/s_{11}^{x}{}'(\alpha)$ (theor.) | $1.047 \pm 0.010$ | | | $0.91 \pm 0.07$ | $0.95 \pm 0.08$ |

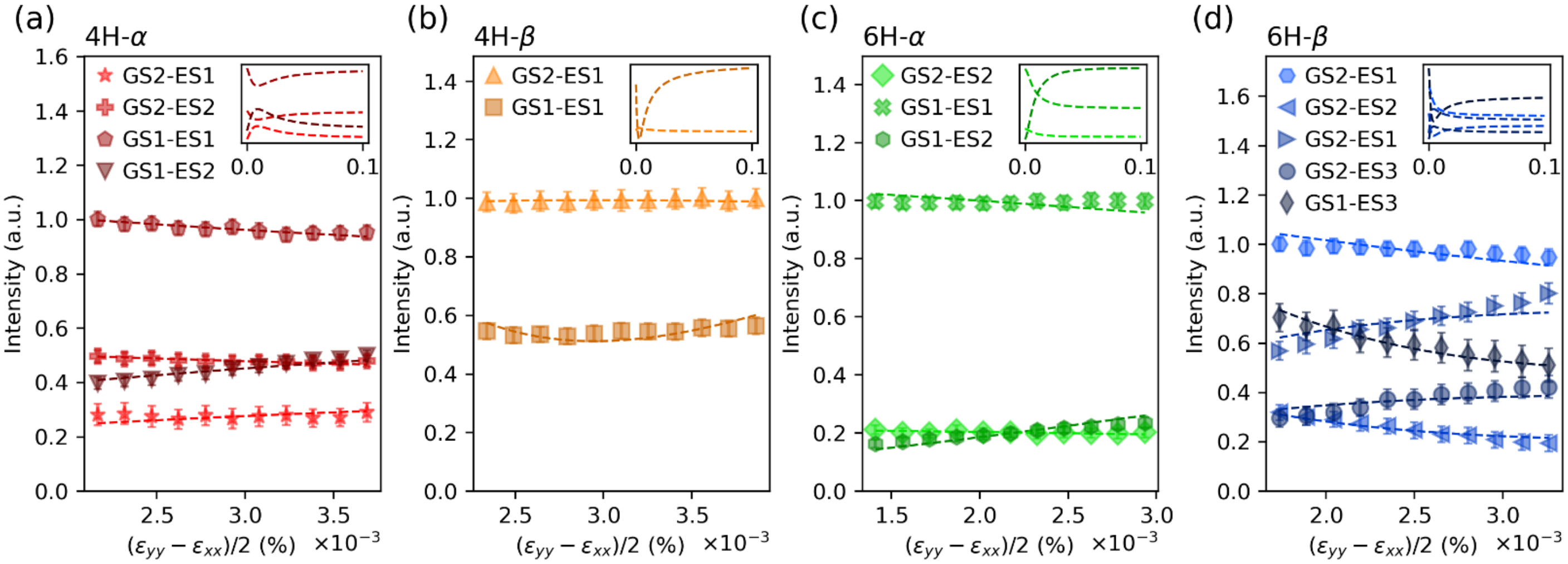

FIG. 4. Photoluminescence intensity of optical transitions versus $(\varepsilon_{yy} - \varepsilon_{xx})/2$ strain. The brightness of each transition is predicted by a model (dashed lines) of the transition dipole matrix element[11] using the calibrated strains (including static $\varepsilon_{nn}^{x}$ and $\varepsilon_{nn}^{y}$ type strain) and strain-orbital couplings. An overall scale factor for each transition and the optical polarization on the 4H and 6H samples are the only free parameters. Insets: extrapolation of the model to higher $\varepsilon_{nn}^{x}$ strains.

This study illuminates promising avenues to use strain to enhance the performance of $V^{4+}$:SiC. First is to use static strain to engineer better spin coherence properties. Previous work showed that ground state spin $T_1$ lifetimes are limited by Orbach multi-phonon relaxation with relaxation rates proportional to $e^{-\Delta/k_B T}$ [25], where $\Delta$ is the GS1-GS2 orbital splitting, such that the increased orbital doublet splitting produced by transverse strain could extend the spin lifetimes[1,5]. There is also significant potential to use strain to tune the optical properties of the defect, such as for tuning defects into resonance for quantum interference of emitted photons, or to enable optical pumping schemes through strain-induced selection rule modification[11,26]. Finally, the strong spin-strain susceptibilities indicate significant promise for coherent acoustic driving of the spin state,[7–9] and developing hybrid quantum systems mediated by phonons. In summary, we have demonstrated that vanadium in silicon carbide is a premier spin-defect for making use of strain to enhance the properties of a qubit and for achieving strong spin-mechanical coupling.

## Acknowledgements

We thank Y. Tsaturyan for helpful discussions. This research was primarily supported by the U.S. Department of Energy, Office of Science; Basic Energy Sciences, Materials Sciences, and Engineering Division (C.W., N.B., J.A., B.P., F.J.H., and D.D.A.) We acknowledge support from the Air Force Office of Scientific Research. We also acknowledge support from the Ministry of Culture and Innovation and the National Research, Development and Innovation Office within the Quantum Information National Laboratory of Hungary (Grant No. 2022-2.1.1-NL-2022-00004) as well as the European Commission for the projects QuSPARC (Grant No. 101186889) and SPINUS (Grant No. 101135699). A.G. acknowledges the high-performance computational resources provided by KIFÜ. B.T. and G.B. acknowledge funding from the German Federal Ministry of Education and Research (BMBF), and German Federal Ministry of Research, Technology, and Space (BMFTR) under Grant Agreement No. 13N16212 (SPINNING), and from the European Union under project 101186889 (QuSPARC).

## Conflict of Interest Statement

The authors have no conflicts to disclose.

## Data Availability Statement

The data that support the findings of this study are available from the corresponding author upon reasonable request.